\documentclass[aps,prd,twocolumn,nofootinbib,floatfix]{revtex4-2}
\usepackage{graphicx}
\usepackage{amsmath}
\usepackage{amssymb}
\usepackage{xcolor}
\usepackage{array}
\usepackage[normalem]{ulem}

\usepackage[colorlinks=true,linkcolor=blue,citecolor=blue,urlcolor=blue]{hyperref}
\hypersetup{pdftitle={Generalizing graph neural network tracking to displaced particles},
  pdfauthor={Jinbo Zhang, Andre Frankenthal}}
\graphicspath{{figures/}}
\begin{document}

\title{Generalizing graph neural network tracking to displaced particles}

\author{Jinbo Zhang}
\email{jinboz1@uci.edu}
\author{Andre Frankenthal}
\email{asterenb@uci.edu}
\affiliation{Department of Physics and Astronomy, University of California, Irvine, California 92697, USA}

\begin{abstract}
Graph neural networks (GNNs) are increasingly used to reconstruct charged-particle tracks in particle physics experiments at the LHC and beyond. They are typically trained on simulated Standard Model (SM) events, where most tracks originate at the interaction point. However, many theories of physics beyond the SM predict long-lived particles whose decays leave displaced tracks far from that point. A tracker trained only on SM events may therefore miss such signatures. Here we investigate the reasons why standard GNN trackers lose efficiency for displaced tracks, and we introduce Canto, a GNN-based tracker built to address these inefficiencies. With a simplified LHC-like detector layout and trained only on simulated SM top-quark pair events, Canto finds nearly all of the displaced muons in a public benchmark of heavy neutral lepton decays, and outperforms other trackers even when they are specifically trained on signal samples. The findings reported here suggest that other GNN trackers trained on SM events alone could also successfully reconstruct displaced tracks with only minor modifications to their architecture.
\end{abstract}

\maketitle

\section{Introduction}
\label{sec:intro}

The Large Hadron Collider (LHC) plays a central role in testing the Standard Model (SM) of particle physics and searching for physics beyond it. Reconstructing the particles produced in each proton-proton collision is the foundation of these studies. As charged particles traverse a tracking detector, they leave a sequence of hits, and the goal of track reconstruction is to group these hits into the true trajectories of individual particles. Since many  physics analyses at the LHC depend on these trajectories, accurate and efficient track reconstruction is essential.

Many theories beyond the SM predict long-lived particles that travel a measurable distance before decaying away from the collision point~\cite{Alimena:2019zri}. A heavy neutral lepton (HNL) is a representative example~\cite{Abdullahi:2022jlv}. Both the ATLAS and the CMS experiments actively search for its decays inside their tracking detectors~\cite{ATLAS:2022atq,CMS:2022fut}. The charged decay products of such particles leave displaced tracks that originate far from the collision point. The standard tracking pipelines at ATLAS and CMS are primarily built for prompt tracks coming from the beam line, so both experiments rely on dedicated reconstruction passes to recover displaced tracks~\cite{ATLAS:2023nze,CMS:2014pgm}. 

\begin{figure*}[t]
\includegraphics[width=\textwidth]{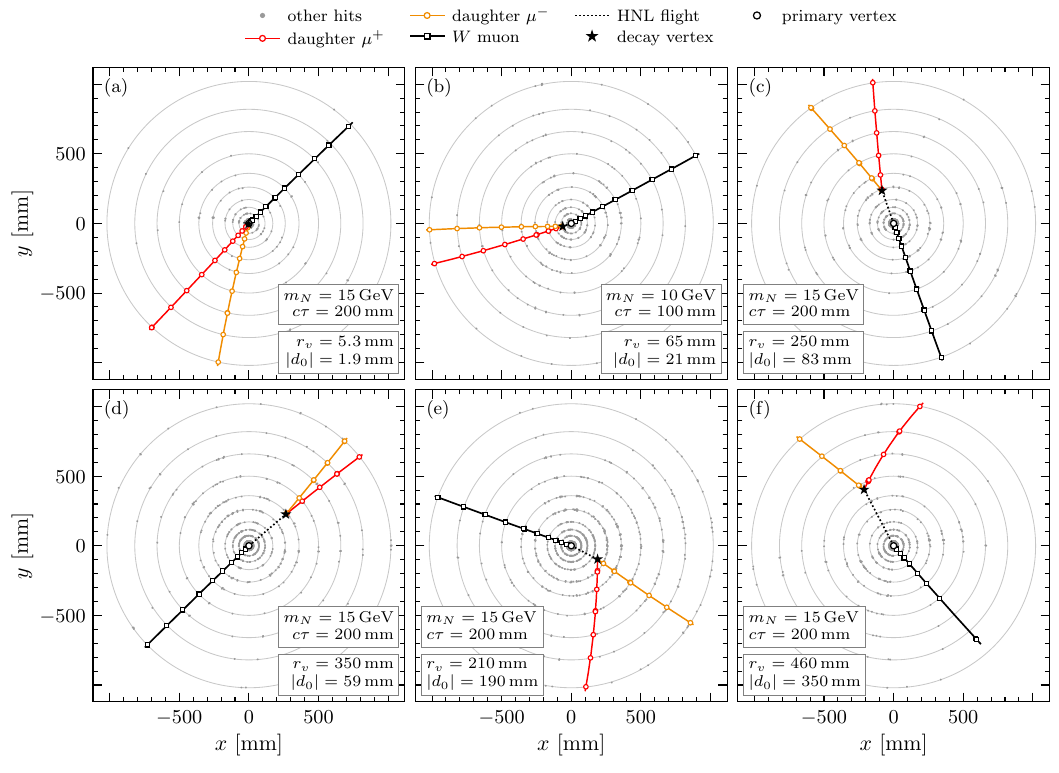}
\caption{\label{fig:event}Displays of six simulated HNL events in the transverse plane, ordered by displacement ($r_v$ in (a)--(d) and $d_0$ in (e) and (f)). The concentric gray circles are the barrel layers (those inside $r = 200$\,mm are pixel layers) and the gray dots are the hits in the barrel.
The colored lines show the fitted trajectories of the two muons from the HNL decay (the HNL daughters), and the black line that of the muon from the $W$ decay (the $W$ muon), each with its hits. The primary vertex is drawn with an open circle at the point of the $W$-muon trajectory closest to the beam line, and the HNL decay vertex with a star at the crossing point of the two daughter trajectories. The two boxes in each panel report the mass and decay length of the sample, the decay radius $r_v$, and the larger $|d_0|$ of the two daughters. Events were chosen to span a range of displacements.}
\end{figure*}

Many recent trackers rely on graph neural networks (GNNs)~\cite{ExaTrkX:2021abe,DeZoort:2021rbj,Caillou:2024smf} to reconstruct tracks. These trackers typically work in three steps: First, a graph is set up in which hits correspond to graph nodes and edges connect pairs of hits that may belong to the same track. This step is referred to as graph construction. Second, an edge classifier (the GNN itself) assigns each edge a score between zero and one, representing the estimated probability that the two hits belong to the same track. Third, a track builder uses these scores to group the hits into tracks.

A GNN-based tracker learns to recognize tracks from simulated events, and in SM events most tracks are prompt (produced at or near the proton-proton collision point). When a class of tracks is absent from the training sample, its reconstruction efficiency can drop sharply. For example, the GNN tracker of the ATLAS Collaboration is trained on top-quark pair events and targets mostly particles produced within 260\,mm of the beam line.

At the LHC and beyond, most existing GNN trackers aimed at reconstructing displaced tracks have been explicitly trained on such signatures. For example, PANDA developed a GNN to identify hyperon decays~\cite{Akram:2025ccu}, and Belle~II trained a GNN on generated displaced particles to better identify their decays~\cite{Reuter:2024kja}. Wang \emph{et al.}~\cite{Wang:2022oer} studied displaced tracks using the Exa.TrkX GNN pipeline~\cite{ExaTrkX:2021abe} trained on simulated HNL events. Even with signal events included in the training sample, the reconstruction efficiency for the displaced HNL decay muons was lower than that for all tracks. The same pipeline has also been applied to simulated quirk events to reconstruct their non-helical tracks~\cite{Sha:2024hzq}. One exception is a recent study for PANDA, in which a GNN tracker trained only on muons from the interaction point reconstructs hyperon decay products~\cite{derWiesche:2026wdb}. But the efficiency was lower for particles produced inside the tracker, and the origin of this loss was left for further study. To our knowledge, no study has determined the sources of inefficiency for displaced tracks in a GNN pipeline.

Training on signal events requires prior knowledge of the signal signature. This introduces a model dependency that may not be desirable or necessary. In a uniform magnetic field, all charged particles follow helical trajectories, so a displaced track has the same shape as a prompt one. It differs only in its starting position, and it therefore may not point back to the beam line. A GNN that recognizes tracks by their local hit geometry (the relative positions of neighboring hits) instead of by their starting point should therefore be able to learn displaced tracks from SM events alone.

In this paper, we (i) investigate the sources of inefficiency to reconstruct displaced tracks in the tracking pipeline; (ii) introduce Canto, a GNN tracker designed to recognize tracks by their local hit geometry; and (iii) test Canto on public samples of HNL decays. Canto is trained only on simulated top-quark pair ($t\bar t$) events, but achieves state-of-the-art performance on displaced track reconstruction tasks.

The rest of this paper is organized as follows. In Sec.~\ref{sec:benchmark}, we describe the samples and baseline tracker configurations used. In Sec.~\ref{sec:losses}, we identify the sources of inefficiency to reconstruct displaced tracks in the standard tracker. We then introduce Canto in Sec.~\ref{sec:canto} and describe the performance improvements obtained with it. Finally, we show in Sec.~\ref{sec:results} that Canto is more efficient than the standard pipeline on the test sets.
\section{Benchmarks and baseline}
\label{sec:benchmark}

Here we describe the samples used in this paper and the detector layout, as well as the baseline tracker that we use as reference. We also discuss the criteria adopted to evaluate and compare different GNN-based trackers.

\subsection{Samples}
\label{sec:samples}

We use the public samples made available by Ref.~\cite{Ju:2022zenodo}.
The signal is an HNL, $N$, that is produced in the decay of a $W$ boson, $pp \to W \to \mu N$, and decays in turn to a neutrino and two muons, $N \to \nu_\mu \mu^+ \mu^-$.
Events were generated with Pythia~8~\cite{Sjostrand:2014zea} at a center-of-mass energy of 13\,TeV and passed through a fast simulation of the ACTS generic detector~\cite{Ai:2021ghi}, a silicon tracker in a uniform magnetic field of 2\,T.
From the beam line outward, the detector has pixel, short-strip, and long-strip layers.
The events have no pileup, and each hit is a point in three dimensions with a smeared position. Each hit carries a truth label matching it to a particle. Note that some hits in the dataset wrongly carry the label of another particle (Appendix~\ref{app:labels}). We keep the labels as given to facilitate comparison with other studies.

Figure~\ref{fig:event} shows event displays of HNL decays with various mass and lifetime combinations. The four samples used are listed in Table~\ref{tab:samples}.
Models are trained on the $t\bar t$ sample or on the two HNL samples. These samples record the parent of each generated particle, and we refer to them as primary HNL samples.
The fourth sample, which we call the external HNL sample, is used for testing only.

\begin{table}[tb]
\caption{\label{tab:samples}Four simulated samples~\cite{Ju:2022zenodo}, and the number of events in each split. The HNL samples differ in the mass $m_N$ and proper decay length $c\tau$ of the HNL. The external sample records no parent labels and is used for testing only. One event was removed from each sample.}
\footnotesize
\renewcommand{\arraystretch}{1.2}
\setlength{\tabcolsep}{3pt}
\begin{ruledtabular}
\begin{tabular}{lccrrrl}
 & $m_N$ & $c\tau$ & \multicolumn{3}{c}{Events} & \\
\cline{4-6}
Sample & (GeV) & (mm) & Train. & Val. & Test & Role \\
\hline
$t\bar t$ & --- & --- & 7999 & 1000 & 1000 & SM training \\
HNL & 10 & 100 & 7999 & 1000 & 1000 & signal \\
HNL & 15 & 200 & 8000 & 999 & 1000 & signal \\
HNL & 15 & 100 & --- & --- & 4999 & external test \\
\end{tabular}
\end{ruledtabular}
\end{table}

\begin{figure*}[t]
\includegraphics[width=\textwidth]{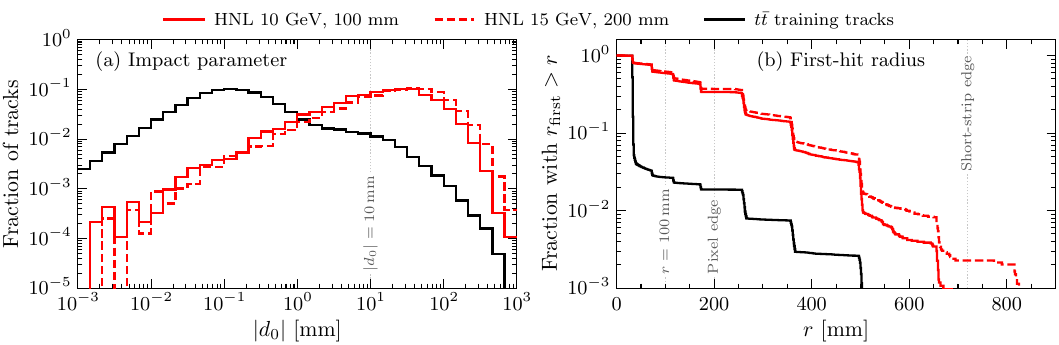}
\caption{\label{fig:d0}Displacement of tracks, computed from the true hits of each particle: (a) fraction of tracks vs.\ impact parameter $|d_0|$, and (b) fraction of tracks whose first hit lies at a radius larger than $r$. The black lines show the tracks of the $t\bar t$ training events, and the red lines the HNL muons in all events of the two primary HNL samples. The dotted lines denote, in (a), the $|d_0|$ threshold of the displaced definition and, in (b), the radius used for the fractions quoted in the text and the outer edges of the pixel and short-strip regions.}
\end{figure*}

The two primary HNL samples were generated with shared random seeds, so events with the same index typically have about 100 underlying-event particles in common and differ only in the HNL decay. To avoid leaking these shared particles between training and testing, we split by event index, assigning each index to the training (80\%), validation (10\%), or test (10\%) set in both samples at once. In what follows, the ``HNL validation events'' are the pooled validation splits of the two primary HNL samples (1999 events), and the ``HNL test sets'' are the two test splits together with the full external HNL sample (6999 events).

\subsection{Displaced tracks}
\label{sec:displaced}

We refer to an HNL muon as displaced if $|d_0| \ge 10$\,mm or $r_v \ge 100$\,mm, where the impact parameter $d_0$ and the decay radius $r_v$ are defined below.
Following Wang \emph{et al.}~\cite{Wang:2022oer}, a target of interest is a charged particle with transverse momentum $p_T > 1$\,GeV, pseudorapidity $|\eta| < 4$, and at least five hits in the detector.

The samples record the hits and the momentum of every particle, as well as the index of the vertex where it was produced, but not the position of that vertex, so the displacement of a particle is estimated from its hits. A circle is fitted to the hits in the plane transverse to the beam; for muons, its radius is fixed by the recorded momentum.
The impact parameter $d_0$ is the closest distance of this circle to the beam line.

The decay radius $r_v$ of an HNL decay is the distance from the beam line to the point where the circles of the two daughter muons cross.
Each of the two crossing points is accepted if it lies inside the first hits of both daughters, with a tolerance of 5\,mm.
If both are accepted, we take the crossing point at which the two trajectories are closer along the beam.
Circles that do not cross are tested in the same way at the point midway between them.
A daughter has no $r_v$ when its partner is not recorded or has fewer than three hits, or when no point is accepted.
Figure~\ref{fig:event} illustrates the two quantities.


The external HNL sample does not record the parent of a particle.
In this sample, we therefore take as HNL daughters the two muons of opposite charge that share a secondary-vertex index with no other generated particle. If several pairs satisfy this requirement, we pick the pair with the smallest index.
In the primary HNL samples, this rule correctly selects the true HNL daughters in more than 99\% of events. In the external sample, a pair is found more than 99\% of the time.


We use two prompt references: muons from the $W$ decays (prompt $W$ muons), and $t\bar t$ tracks with $|d_0| < 1$\,mm (prompt $t\bar t$ tracks). The former are prompt muons in the same events as the HNL muons, and the latter test whether standard tracking performance is preserved in a dense environment.

Figure~\ref{fig:d0} shows the displacement of tracks in the $t\bar t$ sample and of HNL muons in the primary HNL samples.
Displaced tracks are rare in $t\bar t$ events and common in signal.
Of the tracks in the $t\bar t$ training events, only 3.9\% have $|d_0| \ge 10$\,mm and 2.7\% leave their first hit more than 100\,mm from the beam line. For the HNL muons, the fractions are ${>}60\%$ and ${>}50\%$, respectively.

\subsection{The standard tracker}
\label{sec:standard}

The standard pipeline considered here is Exa.TrkX~\cite{ExaTrkX:2021abe} in its \textsc{acorn} implementation~\cite{acorn}, which we refer to as acorn.
This pipeline has three steps: graph construction,  edge classifier, and track building.

For the graph construction step, a neural network maps each hit to a point in a 12-dimensional space, and learns to map hits of the same particle so that they lie close together in the latent space.
An edge joins every pair of hits that are closer than a fixed radius in this space.
The radius is chosen on validation events such that the graph keeps at least 99\% of true edges.

The edge classifier is an Interaction GNN (IGNN)~\cite{Battaglia:2016jem}, which passes messages between hits and edges for eight iterations and takes the hit coordinates $(r, \phi, z)$ as its only inputs. The same architecture is also used in other track-finding studies~\cite{ExaTrkX:2020nyf,DeZoort:2021rbj,Biscarat:2021dlj,Elabd:2021lgo,Heinrich:2024tdf,Zhao:2025daw}.

Finally, the track builder is the connected-components algorithm (CC), which removes every edge with a score below a given threshold; each connected set of hits is then a track.
The acorn framework also provides a stronger builder, CC followed by a walkthrough (CC+walk), which is used by the GNN tracker of ATLAS~\cite{Caillou:2024smf,Poreba:2025gnn4itk}.
When a connected set of hits branches, the walkthrough walks outward from hit to hit along the edge with the highest score, and keeps the longest path, removing the additional branch(es).

We train acorn on the $t\bar t$ samples, and separately on the two primary HNL samples.
Throughout this paper, we take the standard tracker to be acorn ($t\bar t$) with CC as the builder.
This follows the public TrackML example of the acorn code, which is trained on SM events.

\subsection{Criteria for tracker comparisons}
\label{sec:rules}

A track matches a particle if it contains more than half of the particle's hits (completeness) and more than half of its own hits come from that particle (purity). This is known as double-majority matching. The efficiency $\varepsilon$ for a given class of particles (displaced HNL muons, prompt $W$ muons, or prompt $t\bar t$ tracks) is the fraction of those particles, summed over all events of a sample, that are matched to a track. The fake rate is the fraction of tracks with at least five hits that match no particle, evaluated in HNL events. Matched tracks are not required to have five hits, but more than 95\% of tracks matched to displaced HNL muons do.

Efficiency differences are quoted in percentage points (points). Unless stated otherwise, each model is trained for 30 epochs with three random seeds, and quoted values are means over the seeds. More details on the procedure followed can be found in Appendix~\ref{app:procedure}.

\begin{figure*}[t]
\includegraphics[width=\textwidth]{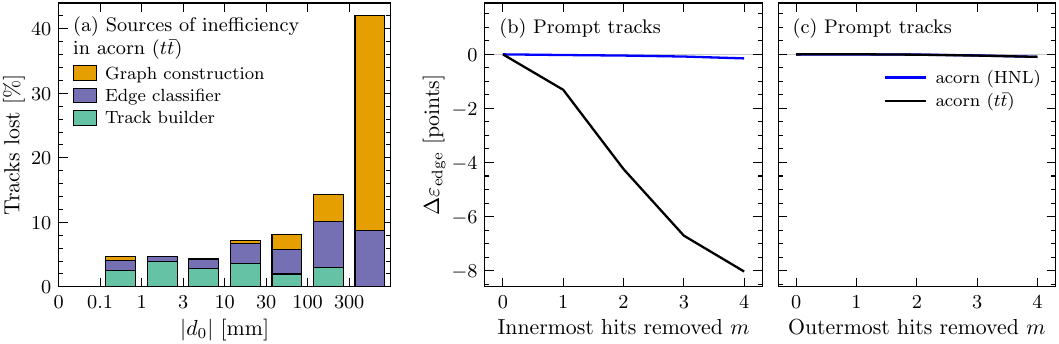}
\caption{\label{fig:losses}Studies of efficiency loss using HNL validation events. (a) Fraction of the HNL muons lost by the standard tracker as a function of impact parameter $|d_0|$, split by pipeline step. The bars are stacked and the bins are drawn with equal width (the last one is open). No loss is observed in the first bin. (b) Change in the edge classifier efficiency of prompt tracks, $\Delta\varepsilon_{\rm edge}$, after $m$ innermost hits are removed, for two classifiers. (c) The same after the $m$ outermost hits are removed. This truncation experiment uses 1145 prompt particles from 300 HNL validation events. 
}
\end{figure*}

\section{Sources of inefficiency for displaced tracks}
\label{sec:losses}

In this section, we study the sources of inefficiency at each of the three steps of the standard tracker pipeline, using validation events only.

In HNL validation events, the efficiency of the standard tracker to find all displaced muons is $(91.2 \pm 0.8)\%$.
It falls as displacement grows, from 99\% for prompt $W$ muons to 86\% for HNL muons with $|d_0|$ between 100 and 300\,mm and about 58\% for HNL muons with $|d_0|$ beyond 300\,mm, though only a few events in the dataset contain such displaced muons.

We use simulation truth to study the loss in each of the three steps. We first find the CC ceiling by defining the efficiency obtained by running the CC builder on only the true edges of the graph (i.e., assuming a perfect classifier); muons missed here lack true edges in the graph. We then define the fraction of muons with a track that satisfy the completeness condition defined above; the loss relative to the CC ceiling efficiency is caused by true edges that scored below threshold, splitting the track (missed true edges). Finally, we define the final efficiency itself, which includes the remaining loss from tracks that fail only the purity condition (caused by track merges).

Table~\ref{tab:budget} shows the results. All three steps in the pipeline lose displaced HNL muons. Of the roughly nine points lost by the standard tracker, about two are lost during graph construction, four in the classifier due to missed true edges, and three in the track builder due to track merges. Figure~\ref{fig:losses}(a) shows the three losses as a function of $|d_0|$ for all HNL daughters. The step with the largest loss varies with the displacement of the track.
Track merges cost a few points in most bins and dominate below about 10\,mm; missed true edges grow with displacement and dominate from 30 to 300\,mm; and beyond 300\,mm, most of the loss is in the graph construction step.

\begin{table}[t]
\caption{Loss budget for all displaced HNL muons in HNL validation events, for acorn models with the CC builder trained on $t \bar t$ events or HNL events. Each loss is the drop from the row above.}
\renewcommand{\arraystretch}{1.2}
\begin{ruledtabular}\label{tab:budget}
\begin{tabular}{lcc}
 & acorn ($t\bar t$) & acorn (HNL) \\
\hline
Initial efficiency (\%)             & 100.0 & 100.0 \\
\quad Graph construction loss (points)  & $-2.1$ & $-1.0$  \\
CC ceiling of the graph (\%)        & 97.9 & 99.0 \\
\quad Missed true edges (points)    & $-3.8$  & $-1.0$  \\
Track completeness (\%)             & 94.1 & 98.1 \\
\quad Track merges (points)         & $-3.0$  & $-2.9$  \\
Final efficiency (\%)               & 91.2 & 95.2 \\
\end{tabular}
\end{ruledtabular}
\end{table}

\subsection{Graph construction}
\label{sec:loss-graph}

By construction, the graph keeps at least 99\% of the true edges in prompt tracks from $t\bar t$ events, but this is not the case for the most displaced tracks. With CC applied to the true edges of the graph, an HNL muon with $|d_0| \geq 300$\,mm can be found only about two thirds of the time. For all displaced HNL muons, the CC ceiling of the graph is $(97.9 \pm 0.5)\%$ for acorn ($t\bar t$) and $(99.0 \pm 0.3)\%$ for acorn (HNL). The graphs of the two models have about the same number of edges, so the difference is most likely caused by the different graph training samples.

\subsection{Edge classifier}
\label{sec:loss-classifier}

Referring to Fig.~\ref{fig:event}, a track can be displaced either because its first hit lies at a larger radius than prompt tracks (high $r_v$), or because its trajectory misses the beam line (high $d_0$).
To understand how much the location of the first hit matters for the efficiency of the edge classifier, we use a controlled truncation experiment. The high-$d_0$ case is discussed in Sec.~\ref{sec:classifier}.

In this experiment, we take prompt tracks and then successively remove their innermost hits.
The hits of each particle are ordered by their distance from the center of the detector, and then the $m$ innermost hits are removed, along with all their edges, before the event is re-scored. We keep the positions of the remaining hits the same, so that the track keeps its original shape while its start position moves outward.
The particles in this experiment have $|d_0| < 1$\,mm, $p_{\mathrm{T}} \ge 2$\,GeV, and at least eight hits, so that at least four remain after truncation. At most five particles are used per event.

We then measure the edge efficiency $\varepsilon_{\rm edge}$, defined as the fraction of true edges with a score above a fixed threshold of 0.35.
To compare the same edges at every $m$, the efficiency is measured on the true edges that remain when four hits are removed.
We report the change
\begin{equation}
\Delta\varepsilon_{\rm edge}(m) = \varepsilon_{\rm edge}(m) - \varepsilon_{\rm edge}(0).
\label{eq:probe}
\end{equation}
As a control, we do the same with the $m$ outermost hits, which shortens the track by the same number of hits but leaves its start position unchanged.

The results are shown in Figs.~\ref{fig:losses}(b) and \ref{fig:losses}(c).
After four inner hits are removed, the edge efficiency of acorn ($t\bar t$) drops by about 8 points.
In contrast, after four outer hits are removed, the efficiency is essentially flat, demonstrating that a shorter track is not the cause of the efficiency drop.
Therefore, the scores of the edge classifier depend non-trivially on the innermost hits of a track, i.e., on the starting position of the track in the detector, and not only on its local hit geometry.
We interpret this behavior as shortcut learning~\cite{Geirhos:2020shortcut}: since nearly every track in $t\bar t$ events starts in the innermost layers, the presence of inner hits is an easy feature to learn.
With signal tracks in the training sample, the classifier has less reason to learn this shortcut, which is consistent with the efficiency of the acorn (HNL) model staying roughly flat for inner-hit removals even at $m = 4$. We investigate how this impacts the efficiency of real displaced tracks in Sec.~\ref{sec:classifier}.

\begin{figure*}[t]
\includegraphics[width=\textwidth]{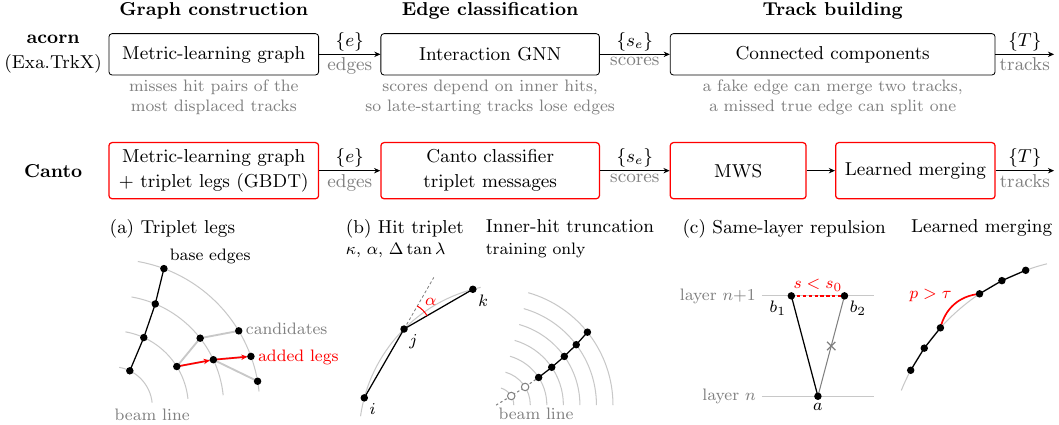}
\caption{\label{fig:pipeline}The three steps of the standard tracker pipeline (top row) and of Canto (bottom row). The gray text in between indicates what the standard tracker loses at each step, and the red boxes describe the Canto modifications. (a) Triplet legs: candidate edges that form a helix-like triplet are added (red) to the base edges of the acorn graph (black). (b) A hit triplet $(i, j, k)$ with relevant features is added to the classifier input.
In training only, the innermost hits of some tracks are removed (open circles). (c) Same-layer repulsion and learned merging.
The figure was drawn with TikZ code written by an AI  assistant.}
\end{figure*}

\subsection{Track builder}
\label{sec:loss-builder}

The CC algorithm joins all hits that are linked by a chain of edges above the threshold, which makes it sensitive to single edge errors in both directions. One fake edge (an edge between hits of two different particles) above the threshold merges two tracks, while one true edge below the threshold splits a track in two. In the loss budget above, inefficiencies caused by split tracks are counted as missed true edges and included in the classifier loss, while those caused by merged tracks are included in the track builder loss. Note that this also affects prompt tracks: in $t\bar t$ validation events, the standard tracker finds only 86\% of prompt $t\bar t$ particles. However, in this case a small fraction of the loss comes from mislabeled hits in the original samples and not from tracker performance (Appendix~\ref{app:labels}).


Training on the signal recovers most of the graph construction and classifier losses, but not the track builder loss (Table~\ref{tab:budget}, right column). It therefore does not remove the need for a better track builder, while also requiring the signal model to be known.


\section{Canto}
\label{sec:canto}

In this section we introduce Canto, a new architecture designed to address the inefficiencies in the reconstruction of displaced tracks described above. With Canto, we modify each of the three steps in the standard pipeline. 
Figure~\ref{fig:pipeline} summarizes the challenges of the standard tracker and the mitigation strategies applied to Canto. 
The model is trained on $t\bar t$ events only, and we write Canto ($t\bar t$) when comparing models.

\subsection{Graph construction}
\label{sec:legs}

In the Canto pipeline, we start with the same acorn graph, but include additional edges. These edges, referred to as legs henceforth, are chosen according to the local hit geometry of the helical track that they would belong to, as illustrated in Fig.~\ref{fig:pipeline}(a).

The legs are all pairs of hits located closer than a radius $r_w = 0.24$ in the latent 12-dimensional space described in Sec.~\ref{sec:standard}. This radius is larger than the default acorn graph radius of 0.16.

Each leg is oriented from the innermost to the outermost hit.
Two legs that share a middle hit form a triplet of hits.
The triplet is then checked for its consistency with a piece of a helix. This check is performed with a gradient-boosted decision tree (GBDT)~\cite{Friedman:2001gbm}, as implemented in scikit-learn~\cite{Pedregosa:2011sklearn}, using 16 features of the triplet, such as transverse bending angle and change in dip angle. 
Importantly, all features are built from differences between the three hit positions, and not from the hit positions themselves.

The GBDT is trained on 400 $t\bar t$ training events. A triplet is considered a positive example if both of its legs are true edges.
A triplet is kept if its GBDT score is above a triplet threshold, and if it is one of the five best triplets of each of its legs.
Both legs of a kept triplet are added to the graph. Pairs of hits on the same layer are also added if both hits lie on kept legs and are less than 30\,mm apart, so that true edges at overlaps between neighboring modules are kept.
The choices of triplet threshold and number of triplets are based on $t\bar t$ validation events. No HNL events are used in this step.

The triplet legs increase the CC ceiling of the graph, at the cost of 18\% more edges in $t\bar t$ validation events. In HNL validation events, the CC ceiling to find displaced muons increases by 1.5 points, and the fraction of muons with $|d_0| \geq 300$\,mm that can be found rises from roughly 67\% to 90\%.

\subsection{Edge classifier}
\label{sec:classifier}

The Canto edge classifier differs from the IGNN employed in acorn in two main ways.

\textit{Inputs.} First, the inputs of Canto do not include the hit coordinates.
A hit is described only by a label that specifies one of six detector regions where it is found (pixel, short strips, or long strips, and either barrel or endcap).
An edge is described by its transverse length, 3D length, and dip angle.

Since a network cannot tell from these inputs alone whether three hits lie on a helix, we add triplets as a third kind of object in the network.
A triplet $(i, j, k)$ is a pair of edges that share the hit $j$, as in Fig.~\ref{fig:pipeline}(b).
With $\mathbf{a} = \mathbf{x}_j - \mathbf{x}_i$, $\mathbf{b} = \mathbf{x}_k - \mathbf{x}_j$, and $\mathbf{c} = \mathbf{x}_k - \mathbf{x}_i$, the circle through the three hits has curvature

\begin{equation}
\kappa = \frac{2\,|\mathbf{a}_\mathrm{T} \times \mathbf{b}_\mathrm{T}|}{|\mathbf{a}_\mathrm{T}|\,|\mathbf{b}_\mathrm{T}|\,|\mathbf{c}_\mathrm{T}|},
\label{eq:kappa}
\end{equation}

where the subscript $\mathrm{T}$ denotes the transverse part of a vector.
On a perfect helix, $\kappa$ (and the dip angle) is the same for all triplets of a track, regardless of the track origin point.
The edge classifier is given five quantities per triplet: $\kappa$, the turning angle $\alpha$ between $\mathbf{a}_\mathrm{T}$ and $\mathbf{b}_\mathrm{T}$, the change of dip angle $\Delta \tan \lambda$, the 3D angle between $\mathbf{a}$ and $\mathbf{b}$, and the ratio of the transverse lengths of the two edges.
Apart from the region label, every input is computed from differences between hit positions.

The network passes messages between hits, edges, and triplets for eight iterations, and each triplet sends a message to its two edges.
To limit the computational cost, only the four straightest triplets of each end of an edge are selected.
The network has about 348,000 parameters, compared with about 264,000 for IGNN.

\textit{Training.} The second difference from IGNN is in the training.
We train the classifier on graphs built from $t\bar t$ training events, using the same number of training steps and optimizer settings as acorn ($t\bar t$), except that some tracks are shortened via an inner-hit truncation procedure.
In every training event, each particle with at least six hits loses its $m$ innermost hits with a 30\% probability, along with all edges associated with these hits.
For a particle with $n$ hits, $m$ is drawn uniformly between 1 and $n {-} 5$, ensuring that at least five hits are left. The draw is repeated in every epoch.

In a uniform field, removing the first $m$ hits of a prompt track does not change its trajectory. This truncation procedure therefore provides input tracks to the classifier with a range of starting points.
However, a truncated prompt track still points back to the beam line (i.e., it still has a low $d_0$), while a real displaced track may not. Displaced tracks that do not point back to the beam line thus remain nearly absent from the training. This is a limitation we plan to address in a future study.

In the truncation experiment described in Sec.~\ref{sec:loss-classifier}, we found a large difference in performance between networks trained with truncation and those without. To isolate truncation as the causal mechanism of this performance gain (vs.\ the changes in inputs to the Canto classifier), we trained three additional models: a Canto-like classifier but without truncation, an IGNN widened to about the same number of parameters as Canto and without truncation, and an IGNN with the original number of parameters but with truncation. We found the third model to have the highest performance of the three, demonstrating that truncation is indeed the more meaningful modification. We attribute this to message passing, which allows the network to infer whether a track continues inward even without knowledge of the hit coordinates, and in $t\bar t$ events almost all tracks do continue inward. Edges at the start of a track with a large first-hit radius therefore look unlike those seen in training. 

Since the truncation experiment applies the same operation as the training, it shows only that the classifier's sensitivity to where a track starts can be removed. We want to understand whether this also improves the reconstruction of real displaced tracks. For this purpose, we trained IGNN and Canto, with and without truncation, using acorn graphs as input and CC as the track builder.
The first four rows of Table~\ref{tab:ablation} show the efficiency for reconstructing displaced HNL daughters in HNL validation events for the four combinations. It is clear that the edge classifier efficiency gains from truncation do not translate into an overall tracking efficiency gain. Instead, all of the real Canto efficiency gains come from the input modifications.

Nevertheless, improvements in the edge classifier due to truncation can have a meaningful impact in metrics other than track efficiency. For the same fake rate, more true edges are kept at the inner end of a displaced track, an effect that is larger for IGNN inputs than for Canto inputs.
Since the innermost hits determine the origin of a track, more such hits kept should correspond to a higher precision in track extrapolation, and thus to a better decay vertex resolution. A better understanding of the resulting vertex quality is left for a future study.

\subsection{Track builder}
\label{sec:builder}

The track builder of Canto, referred to as learned merging (LM), has two stages, as summarized in Fig.~\ref{fig:pipeline}(c).

The first stage applies the mutex watershed (MWS) algorithm~\cite{Wolf:2021mws} to the edges. Given a graph with attractive and repulsive edges, the MWS algorithm determines an optimal partition set by visiting the edges in order of decreasing weight, and merging two clusters that are joined by an attractive edge, unless a repulsive edge already separates them. Each repulsive edge forbids the later merging of the two clusters connected by it.

We impose the additional physical requirement that an outgoing particle must cross a detector layer only once, apart from possible overlaps between neighboring modules.
Therefore, two hits on the same layer not connected by the edge classifier should belong to different tracks (same-layer repulsion). Each edge has a classifier score $s$, and attractive edges are defined as those having $s > s_0$ for a choice of $s_0$. Edges with $s < s_0$ are classified as repulsive if their two hits are located in the same detector layer. Otherwise, the edge is dropped entirely.

Each edge is then assigned the weight

\begin{equation}
w = \operatorname{logit}(s) - \operatorname{logit}(s_0), \qquad \operatorname{logit}(s) \equiv \ln\frac{s}{1-s}.
\label{eq:weight}
\end{equation}

The edges are visited in order of decreasing absolute weight, $|w|$, so that the most certain decisions are taken first.
In Canto we use $s_0 = 0.2$, which results in relatively few cluster merges but also leaves many tracks split.
With this repulsion criterion, one fake edge is much less likely to merge two tracks that cross the same detector layer.

The second stage, the actual learned merging algorithm, is employed to join the remaining track fragments.
For each pair of nearby fragments, a second GBDT gives the probability $p$ that the two belong to one particle.
The input features of this GBDT include the sizes of the two fragments, their separations, and differences in curvatures and angles. They also include the fit quality of a helix fit that assumes both fragments belong to the same particle. As in the triplet selection and the edge classifier, this GBDT is given no absolute hit positions.
Pairs of fragments are then merged in order of decreasing $p$, as long as $p > \tau$, where $\tau$ is a merging threshold, and the two fragments share at most one layer.
This GBDT is trained for each classifier on 2000 training events scored by that classifier; for Canto, these events are truncated as in training.

Since LM takes the same input as CC, namely the graph with edge scores, it can also replace CC as the track builder for acorn models, where the GBDT is trained on the scores of the IGNN classifier.
We use this in our ablation tests described in the following sections to separate the effect of the classifier from that of the builder.

\subsection{Ablation tests}
\label{sec:ablation}

In HNL validation events, the three Canto changes described earlier together increase the efficiency for reconstructing displaced muons by more than 7 points.
Table~\ref{tab:ablation} lists the various tracker configurations tested, including the choice of graph construction (acorn vs.\ Canto), edge classifier (IGNN vs.\ Canto), and track builder (CC vs.\ LM). We also test configurations with and without truncation as described in \mbox{Sec.~\ref{sec:classifier}}.

The classifier and the builder each increase the overall efficiency, but their gains overlap. Changing the builder alone (the IGNN with LM, fifth row) or the classifier alone (the Canto classifier with CC, fourth row) increases the efficiency by roughly five points relative to the standard tracker (first row). With both changes, an additional two points is gained (sixth row).
The LM builder also lowers the fake rate by more than half.
This overlap in performance gain can be attributed to tracks that can be recovered by either change: better edge scores leave fewer fake edges for CC to merge on, and a better builder that tolerates more fake edges needs less reliable input from the edge classifier.

Using the triplet legs of Canto (last row) does not seem to change the efficiency meaningfully. Their main effect is to increase the CC ceiling of the graphs, as discussed in Sec.~\ref{sec:legs}.

\begin{table}[tb]
\caption{\label{tab:ablation}Efficiency $\varepsilon$ for the displaced muons and fake rate (FR) in the HNL validation events, from the standard tracker (first row) to Canto ($t\bar t$) (last row), all trained on $t\bar t$ events. The classifier in each row is trained on the indicated graph input, with or without inner-hit truncation. 
Differences in the text were computed before rounding.}
\footnotesize
\setlength{\tabcolsep}{2.5pt}
\renewcommand{\arraystretch}{1.2}
\begin{ruledtabular}
\begin{tabular}{llllcc}
Graph & Classifier & Trunc. & Builder & $\varepsilon$ (\%) & FR (\%) \\
\hline
acorn & IGNN & no & CC  & $91.16 \pm 0.85$ & 2.99 \\
acorn & IGNN & yes & CC  & $91.79 \pm 1.23$ & 3.13 \\
acorn & Canto & no & CC  & $96.02 \pm 0.53$ & 2.57 \\
acorn & Canto & yes & CC  & $96.62 \pm 0.51$ & 2.94 \\[3pt]
acorn & IGNN & no & LM  & $96.39 \pm 0.49$ & 1.43 \\
acorn & Canto & yes & LM  & $98.10 \pm 0.37$ & 1.25 \\
Canto & Canto & yes & LM  & $98.47 \pm 0.36$ & 1.00 \\
\end{tabular}
\end{ruledtabular}
\end{table}

The repulsion and merging thresholds $s_0$ and $\tau$, as well as several design choices, were made using HNL validation events. Next we report our results on HNL test events, which were not used in any way during development.
\section{Results}
\label{sec:results}

The HNL test sets used to evaluate the performance of Canto hold 5013 displaced muons, 3861 of them in the external sample. Table~\ref{tab:test} lists the results.

\begin{table*}[t]
\caption{\label{tab:test}Results on the HNL test sets: efficiency $\varepsilon$ for the displaced muons, lead of Canto ($t\bar t$) over each tracker for the same events, efficiencies for prompt $W$ muons and for prompt $t\bar t$ tracks (the latter in the $t\bar t$ test events), and fake rate. The first row is the standard tracker baseline. 
Leads were computed before rounding.}
\renewcommand{\arraystretch}{1.2}
\begin{ruledtabular}
\begin{tabular}{llccccc}
 & & \multicolumn{2}{c}{Displaced muons} & & & \\
\cline{3-4}
Model & Builder & $\varepsilon$ (\%) & Lead of Canto (points) & $W$ muons (\%) & Prompt $t\bar t$ (\%) & Fake rate (\%) \\
\hline
acorn ($t\bar t$) & CC & $89.74 \pm 0.40$ & $9.08 \pm 0.39$ & $98.59 \pm 0.15$ & $86.51 \pm 0.35$ & $2.97 \pm 0.05$ \\
acorn (HNL) & CC & $93.86 \pm 0.34$ & $4.96 \pm 0.33$ & $98.37 \pm 0.18$ & $84.25 \pm 0.35$ & $2.96 \pm 0.05$ \\
acorn ($t\bar t$) & CC+walk & $93.86 \pm 0.57$ & $4.96 \pm 0.56$ & $99.49 \pm 0.09$ & $94.16 \pm 0.33$ & $2.38 \pm 0.16$ \\
acorn (HNL) & CC+walk & $97.33 \pm 0.26$ & $1.49 \pm 0.25$ & $99.61 \pm 0.08$ & $93.64 \pm 0.25$ & $1.58 \pm 0.04$ \\
acorn ($t\bar t$) & LM & $96.00 \pm 0.28$ & $2.82 \pm 0.26$ & $99.69 \pm 0.07$ & $95.38 \pm 0.15$ & $1.40 \pm 0.03$ \\
acorn (HNL) & LM & $97.53 \pm 0.24$ & $1.30 \pm 0.23$ & $99.60 \pm 0.08$ & $94.57 \pm 0.17$ & $1.45 \pm 0.03$ \\
Canto ($t\bar t$) & LM & $98.82 \pm 0.14$ & --- & $99.76 \pm 0.06$ & $96.25 \pm 0.20$ & $1.00 \pm 0.02$ \\
\end{tabular}
\end{ruledtabular}
\end{table*}

\subsection{Canto's overall performance}
\label{sec:main}

Canto ($t\bar t$) finds 98.8\% of displaced muons, compared with 89.7\% for the standard tracker, with roughly one third of the fake rate. This includes the gain obtained by replacing CC with LM. A comparison using the same track builder is given below.

The improvement for displaced tracks does not come at the expense of prompt tracks or of the fake rate.
In Table~\ref{tab:test}, Canto ($t\bar t$) has the lowest fake rate and the highest efficiency for both prompt $t\bar t$ tracks and prompt $W$ muons.
The low efficiency for prompt $t\bar t$ particles in the CC rows is caused by the builder; with CC+walk or LM, the same acorn models reach about 94--95\% efficiency. The CC builder loses these tracks because a single misclassified edge can merge two tracks or split one, thereby failing the completeness or purity criteria.

Comparing Canto trained on $t\bar t$ events against an acorn model that is actually trained on signal events (but still with CC builder) shows that the former outperforms the latter by about 5 points. Canto is also more efficient for $W$ muons and for prompt $t \bar t$ tracks.

We also test two stronger acorn baselines where the CC builder is replaced with CC+walk or LM.
Canto ($t\bar t$) outperforms both, though with smaller leads, the smallest of which is against acorn (HNL) with the LM builder (1.3 points). This baseline was trained on signal events and includes the same LM builder as Canto.


\begin{figure*}[t]
\includegraphics[width=\textwidth]{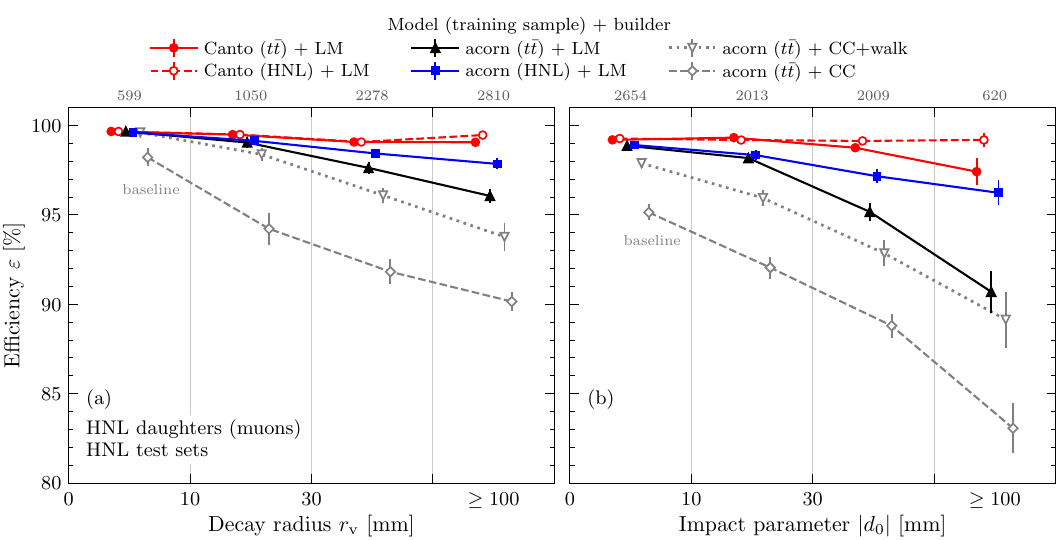}
\caption{\label{fig:rv}Efficiency for HNL muons in the HNL test sets as a function of (a) the decay radius $r_v$ and (b) the impact parameter $|d_0|$, for Canto ($t\bar t$) and Canto (HNL), for both acorn models with LM, and for acorn ($t\bar t$) with CC and with CC+walk. The standard tracker, acorn ($t\bar t$) with CC, is marked ``baseline''.
The number of HNL muons in each bin is written above the plot. Bins are drawn with equal width, and the last one is open. Panel (a) holds the muons with an $r_v$, and (b) all HNL muons.
}
\end{figure*}

\subsection{Dependence on displacement}
\label{sec:rv}

The performance difference between Canto ($t\bar t$) and the baseline models is larger at large decay radii.
Figure~\ref{fig:rv} shows the efficiency for the HNL muons as a function of the decay radius and of the impact parameter.
Note that, unlike Table~\ref{tab:test}, the figure also includes muons that are not displaced, so the points do not average to the entries of the table.

Near the beam line, all trackers with the LM builder agree and find nearly every muon. The difference grows with displacement.
The standard tracker (gray dashed line) falls steadily in both panels and is the lowest in every displacement bin.
Adding the walkthrough to CC (gray dotted line) recovers part of this loss, and replacing CC with LM (black line) recovers even more, with fewer fake tracks at each step of the pipeline (Table~\ref{tab:test}).
Since these three trackers share the same classifier, the gaps between them come from the builder.
The black and red solid lines share the same builder, and the gap between them is therefore due to the graph and the classifier of Canto.

In $r_v$, the efficiency of Canto ($t\bar t$) is nearly flat, while that of both acorn models with LM falls.
In $|d_0|$, Canto ($t\bar t$) is nearly flat up to 100\,mm and begins to fall for larger displacements. The last bin holds few muons with such large displacements, which are nearly absent in training (Sec.~\ref{sec:classifier}).
In this bin, Canto ($t\bar t$) seems to outperform acorn (HNL) with LM, though the statistical precision is not sufficient to definitively establish this advantage.

The benchmark used in this work has too few tracks to test the largest impact parameters.
For comparison, the large-radius tracking of ATLAS accepts tracks with $|d_0|$ up to 300\,mm~\cite{ATLAS:2023nze}, and a recent ATLAS search for HNLs with a displaced vertex uses vertices at radii from 4 to 300\,mm~\cite{ATLAS:2022atq}.

\subsection{Training on signal events}
\label{sec:signal}

If Canto recognizes a track by its local hit geometry, training on the signal should provide little additional gain.
We test this hypothesis with Canto (HNL), the same tracker but trained on the two primary HNL samples.
This training sample has twice as many events as the $t\bar t$ sample.

Training on the signal raises the efficiency of Canto by about 0.4 points and that of acorn with LM by 1.5 points.
For comparison, Canto ($t\bar t$) is roughly one point below the CC ceiling of its graph in the HNL validation
events.

The open circles in Fig.~\ref{fig:rv} show Canto (HNL).
Canto ($t\bar t$) comes within half a point of it in every bin except the last bin of $|d_0|$, where training on the signal adds about 1.8 points.
Training on the signal thus seems to increase Canto's efficiency, though the effect is not as large as the one observed with the baseline models.

\section{Conclusions}
\label{sec:conclusions}

In this work, we have identified and measured the sources of inefficiency of GNN-based trackers in the task of reconstructing displaced tracks, and we have introduced Canto, a GNN tracker designed to address those inefficiencies.

Standard GNN trackers lose displaced tracks in all three steps of their pipelines: graph construction, edge classifier, and track builder. Graphs can miss true edges of the most displaced tracks, the edge classifier performance depends on the existence of the innermost hits of a track, and the track builder can merge or split real tracks into artificial ones.

Canto was designed to improve performance in each of these tasks, while remaining signal-agnostic. In the graph construction step, we include additional edges that form triplet legs, which are likely to belong to a real track even if a middle edge is missing. In the classifier, we remove absolute hit coordinates and add hit triplets to the set of input features for message passing, and we perform a truncation procedure during training that removes inner hits at random so that the classifier sees tracks that start away from the beam line. Finally, we build tracks from the edge scores with same-layer repulsion and learned merging. Canto is trained only on samples of top-antitop quark pairs.

Several benefits result from these modifications, leading to a higher overall tracking efficiency for displaced tracks, when tested on samples of heavy neutral lepton (HNL) decays to muons. Trained on $t\bar t$ events only, Canto finds 98.8\% of displaced muons in the HNL test sets, compared with 89.7\% for the standard tracker, and with roughly one third the fake rate. Performance gains are also obtained relative to other, more robust tracker baselines. The truncation procedure applied during the edge classifier training, while not resulting in a meaningful increase in overall tracking efficiency, does lead to more complete and better tracks. We expect that such tracks will have better quality and lead to more precise reconstructed vertices, though this investigation is left for a future study.

To better demonstrate the signal-agnostic nature of Canto, we additionally train the model with samples of HNL decays. We find only a small performance gain from this, as expected, compared to the baseline models that display a larger boost in performance when trained on the signal events.

The code of Canto, the comparison criteria set in advance, and the tables of our results are made available publicly~\cite{SM}.

The main limitations of this study include the benchmark samples, which contain no pileup and only a simplified detector produced with a fast simulation package and a uniform magnetic field. Only one signal model is available, with few combinations of particle mass and lifetime. These samples contain few decays with large impact parameter $d_0$, which precludes a detailed study of the performance at larger displacements. Canto has also not been optimized for speed. We plan to include detailed timing and cost studies in a follow-up paper containing samples with pileup.

Nevertheless, the findings reported here suggest that other general-purpose GNN-based trackers could increase their sensitivity to displaced tracks by adopting one or more of the techniques described here. We particularly encourage the exploration of such truncation techniques to increase displaced-track performance without the need to train on specific signal models.

\begin{acknowledgments}
This work utilized the infrastructure for high-performance and high-throughput computing, research data storage and analysis, and scientific software tool integration built, operated, and updated by the Research Cyberinfrastructure Center (RCIC) at the University of California, Irvine (UCI). The RCIC provides cluster-based systems, application software, and scalable storage to directly support the UCI research community.
\url{https://rcic.uci.edu}.
\end{acknowledgments}

\makeatletter\@secpenalty=\@M\makeatother
\section*{AI Use Disclosure}
This work was carried out with the help of the large language models Claude Opus 5.5 and Claude Fable 5.2 (Anthropic), used through the agentic coding tool Claude Code.
After we proposed the ideas of the study, the models wrote most of the code and ran the analysis, and assisted us with result interpretation and analysis design decisions.

The models also provided initial drafts of the paper, which were heavily edited and scrutinized by us.
We directed and supervised the work, and we take full responsibility for the contents of this paper.

\appendix
\section{Incorrect hit labels}
\label{app:labels}

Each hit in the samples of Ref.~\cite{Ju:2022zenodo} carries the label of a single particle.
On detector modules crossed by exactly two particles, the two hits sometimes carry each other's label incorrectly.
We found this by fitting the trajectory of each particle to its own hits on modules with single crosses, and by comparing each hit of a module with two crosses to the two fitted trajectories.
Of the ambiguous modules, about 14\% have the two labels exchanged.
The rate is about the same in the $t\bar t$ and HNL validation events.
Since each hit carries a single label, the exchange cannot be undone from the files without such a fit.

In this work we keep the labels as given to facilitate comparison with other benchmarks. Earlier studies using these samples report no such correction~\cite{Wang:2022oer}.
The exchange has little effect on the displaced daughters, since in the HNL validation events, repairing the exchanged labels increases the efficiency by only about half a point, for IGNN and for Canto, using the CC builder.
The first hit of a prompt $t\bar t$ track carries an exchanged label far more often than that of a displaced daughter.
So for prompt $t\bar t$ tracks, the effect of the label exchange is larger, about 3 points.

\section{Detailed tracker comparison procedure}
\label{app:procedure}

\begin{table*}[t]
\caption{\label{tab:cutrule}Results on the HNL test sets for the two acorn models with CC when the cut of each training is selected by the cut rule (Appendix~\ref{app:cutrule}). The columns are the same as those of Table~\ref{tab:test}.}
\renewcommand{\arraystretch}{1.2}
\begin{ruledtabular}
\begin{tabular}{llccccc}
 & & \multicolumn{2}{c}{Displaced muons} & & & \\
\cline{3-4}
Model & Builder & $\varepsilon$ (\%) & Lead of Canto (points) & $W$ muons (\%) & Prompt $t\bar t$ (\%) & Fake rate (\%) \\
\hline
acorn ($t\bar t$) & CC & $89.75 \pm 0.39$ & $9.07 \pm 0.39$ & $98.61 \pm 0.14$ & $86.19 \pm 0.29$ & $3.02 \pm 0.05$ \\
acorn (HNL) & CC & $91.66 \pm 1.52$ & $7.16 \pm 1.52$ & $97.58 \pm 0.36$ & $83.22 \pm 1.39$ & $2.99 \pm 0.03$ \\
\end{tabular}
\end{ruledtabular}
\end{table*}

This appendix describes how the uncertainties are computed, how the working point of each tracker is chosen, what the results are under a rule for the CC threshold that we fixed before using the test sets, and what a longer training changes.

\subsection{Uncertainties}

The uncertainty $\sigma$ of an efficiency combines a bootstrap term and a seed term:
\begin{equation}
\sigma^2 = \sigma_{\rm boot}^2 + \frac{s_{\rm seeds}^2}{3},
\label{eq:sigma}
\end{equation}
where $\sigma_{\rm boot}$ is the bootstrap uncertainty~\cite{Efron:1979bxm} of the mean, from resampling the events, and $s_{\rm seeds}$ is the standard deviation of the three seeds.
Events with the same index in the two primary HNL samples are resampled together.
For a difference between two trackers, the same events are resampled for both, and the seed terms of both are added.

\subsection{Working points}

A tracker can trade efficiency against fake rate, so we compare all trackers under one limit on the fake rate, FR$^*$~=~3.09\%.
This limit is set by acorn (HNL) with CC.
We scan one edge-score threshold common to its three trainings and find the value that gives the highest efficiency for all target particles (Sec.~\ref{sec:displaced}) in the HNL validation events.
FR$^*$ is the fake rate at that value, which is used for nothing else.

The working point of each tracker is then chosen on the same validation events: among the settings of its track builder with a fake rate of at most FR$^*$, we take the one with the highest efficiency for the displaced HNL muons.
For CC, the setting is the edge-score threshold of Sec.~\ref{sec:standard}, which we call the cut.
It is chosen separately for each training, and we refer to the chosen value as the most efficient cut.
Every training of 30 epochs has a cut with a fake rate within FR$^*$ except one training of the IGNN with truncation (Sec.~\ref{sec:classifier}).
For it we take the cut with the lowest fake rate, which is why the second row of Table~\ref{tab:ablation} has a fake rate above FR$^*$.
For CC+walk and for LM (Sec.~\ref{sec:builder}), settings whose efficiency is within one binomial standard error of the highest count as tied, and among them we take the one with the lowest fake rate.

\subsection{The cut rule fixed in advance}
\label{app:cutrule}

Before the first use of the test sets, we fixed in writing the uncertainty of Eq.~(\ref{eq:sigma}), three comparisons of Canto with the acorn models with CC, and a rule for the cut of CC~\cite{SM}.
This rule, which we call the cut rule, takes for each training the cut with the largest fake rate that does not exceed FR$^*$.
Its purpose was to compare the trackers at nearly equal fake rates.

The cut rule does not always select the most efficient cut, because the fake rate of CC does not fall steadily as the cut rises.
For acorn ($t\bar t$), the two cuts differ in one of the three trainings.
In the HNL validation events, the efficiency for the displaced HNL muons is $(91.11 \pm 0.83)\%$ at the cut rule and $(91.16 \pm 0.85)\%$ at the most efficient cuts.
For acorn (HNL), the cut rule selects a much lower cut in two of the three trainings, and the efficiency is $(92.81 \pm 1.32)\%$ at the cut rule and $(95.24 \pm 0.57)\%$ at the most efficient cuts.
The main text uses the most efficient cuts; the results at the cut rule follow.

Table~\ref{tab:cutrule} lists the results on the HNL test sets with both acorn models at the cut rule.
Canto ($t\bar t$) leads acorn (HNL) with CC by $7.16 \pm 1.52$ points, compared with $4.96 \pm 0.33$ points in Table~\ref{tab:test}.
Most of the uncertainty of this lead comes from the spread of the three trainings of acorn (HNL).
Canto ($t\bar t$) misses about one seventh as many displaced HNL muons as acorn (HNL) at the cut rule.
With the acorn models at the cut rule, Canto ($t\bar t$) also meets the requirements of the three comparisons fixed in advance~\cite{SM}.
With the threshold $\tau$ chosen on $t\bar t$ validation events alone, the lead over the standard tracker at the cut rule is $9.08 \pm 0.39$ points, compared with $9.07 \pm 0.39$ points in Table~\ref{tab:cutrule}.

\subsection{Longer training}

To check whether 30 epochs are enough for the two acorn models, we continued the training of each edge classifier to 60 epochs.
In the HNL validation events and at the working points defined above, the efficiency for the displaced HNL muons changes by less than twice the uncertainty of the change for both models, with CC and with LM.
The seed term of these changes is taken from the three per-seed changes, because each longer training continues a training of the same seed.
One of the longer trainings of acorn ($t\bar t$) has no cut with a fake rate within FR$^*$, and for it we take the cut with the lowest fake rate.
At the cut rule, the efficiency of acorn (HNL) with CC rises by $1.40 \pm 0.53$ points, but this rise comes from the different cuts that the rule selects for the longer trainings.
The acorn models in the rest of this paper are those trained for 30 epochs.

\vspace*{4\baselineskip}\vfill

\bibliography{references}

\end{document}